\documentclass[10pt,superscriptaddress,aps,prl,twocolumn,notitlepage,floatfix]{revtex4-1}
\usepackage{amsmath,amssymb,amsthm,bm,graphicx,xcolor}
\usepackage[colorlinks=true,citecolor=blue,linkcolor=blue,urlcolor=blue]{hyperref}
\hypersetup{pdftitle={The Holevo Cram\'er--Rao bound: explicit form and single-copy attainability},pdfauthor={Chang Niu, Jia-Xuan Liu, Chunfeng Wu, Jingyun Fan, Sixia Yu},pdfsubject={Explicit HCRB, optimal observables, and single-copy attainability}}
\allowdisplaybreaks
\AtBeginDocument{\lefthyphenmin=2\righthyphenmin=3}
\newcommand{\ket}[1]{\lvert #1\rangle}
\newcommand{\bra}[1]{\langle #1\rvert}
\newcommand{\braket}[2]{\langle #1\vert #2\rangle}
\newcommand{\ketbra}[2]{\lvert #1\rangle\langle #2\rvert}
\newcommand{\Tr}{\operatorname{Tr}}
\newcommand{\tr}{\operatorname{Tr}}

\newcommand{\mS}{\mathcal{S}}
\newtheoremstyle{reference}
  {\topsep}{\topsep}{\itshape}{\parindent}
  {\normalfont\bfseries}{}{1em}
  {\thmname{#1}\thmnumber{ #2.}\thmnote{ (#3)}}
\theoremstyle{reference}

\begin{document}
\title{Explicit Holevo Cram\'er--Rao bound and its single-copy attainability}
\author{Chang Niu}
	\affiliation{Department of Modern Physics and National Laboratory for Physical Sciences at Microscale, University of Science and Technology of China, Hefei, Anhui 230026, China}
	\author{Jia-Xuan Liu}
	\affiliation{Department of Modern Physics and National Laboratory for Physical Sciences at Microscale, University of Science and Technology of China, Hefei, Anhui 230026, China}
	\author{Chunfeng Wu}
	%\email{chunfeng\_wu@sutd.edu.sg}
	\affiliation{Science, Mathematics and Technology, Singapore University of Technology and Design, 8 Somapah Road, Singapore 487372, Singapore}

	\author{Jingyun Fan}
	\email{fanjy@sustech.edu.cn}
	\affiliation{Department of Physics and Shenzhen Institute for Quantum Science and Engineering, State Key Laboratory of Quantum Functional Materials and Center for Advanced Light Source, Southern University of Science and Technology, Shenzhen 518055, China}
	\affiliation{Hefei National Laboratory, University of Science and Technology of China, Hefei 230088, China}

	\author{Sixia Yu}\email{yusixia@ustc.edu.cn} 
	\affiliation{Department of Modern Physics and National Laboratory for Physical Sciences at Microscale, University of Science and Technology of China, Hefei, Anhui 230026, China}
	\affiliation{Hefei National Laboratory, University of Science and Technology of China, Hefei 230088, China}

\begin{abstract}
The Holevo Cramér–Rao bound sets the ultimate precision limit for multiparameter quantum estimation asymptotically attainable through collective measurements, which are in general experimentally demanding. Determining when the same precision can be realized using  single-copy measurements, which are experimentally more accessible,  is therefore essential in practice. Here we derive an explicit formulation for the Holevo bound and characterize a complete family of optimal observables attaining it. A single-copy measurement attains the Holevo bound
if and only if this family contains a jointly measurable member,
possibly on an enlarged Hilbert space.   For pure-state models, as this family of optimal observables can always  be completed to a weakly commutative set, our results provide explicit construction of optimal estimation strategy.  
Our results characterize when the Holevo bound is exactly attainable by single-copy measurements and provide a constructive approach to designing optimal estimation strategies.

\end{abstract}
\maketitle

\section{Introduction}

Precise parameter estimation underpins advances in science
and technology, from imaging and clock synchronization to
precision interferometry and tests of fundamental physics
~\cite{Paris2009,Szczykulska2016,Albarelli2020,LowImaging,
PreskillClock,AbbottGW,YeZoller,Humphreys,Proctor}.
The central tasks of estimation theory are to establish
fundamental bounds on the mean-square error (MSE) matrix,
which characterizes estimation performance, and to identify
strategies that attain these bounds.
In classical estimation theory, the Cram\'er--Rao inequality
bounds the MSE matrix from below by the inverse Fisher information matrix.
In quantum estimation, Fisher information depends on the
choice of measurement. Helstrom's symmetric logarithmic
derivative (SLD) and quantum Fisher information matrix (QFIM)
establish a measurement-independent quantum Cram\'er--Rao
bound (QCRB)~\cite{Helstrom1967,Helstrom,Helstrom1976,
BraunsteinCaves}.
While attainable in single-parameter estimation, the SLD
QCRB does not explicitly account for the incompatibility
of measurements that optimize different parameter
directions~\cite{GillMassar,Ragy}.
The Holevo Cram\'er--Rao bound (HCRB) incorporates
measurement incompatibility into a lower bound on the
weighted MSE~\cite{Holevo} and is asymptotically attainable
through collective measurements under suitable regularity
conditions~\cite{KahnGuta2008,KahnGuta,YamagataLAN,Yang}.

Attaining quantum precision bounds in multiparameter
estimation remains a fundamental challenge.
Single-copy saturation of the SLD QCRB was identified
as one of five open problems in quantum information
theory~\cite{HorodeckiRudnickiZyczkowski2022}.
Recent studies have explored the optimization of sensing
strategies through probe preparation, quantum controls,
and measurement design~\cite{ZhouRecursive,ZhouZhang2026,
LiHuChenYangYuan2026}, while the computational hardness
of deciding attainability has also been considered
~\cite{ConlonNPHard2026}.
For the HCRB, progress has been made in both its
evaluation and attainability.
Semidefinite programming provides a general numerical
method~\cite{SDP}, while analytical expressions are known
for certain two-parameter models
~\cite{Suzuki,Yamagata,Sidhu,NiuYu} and specialized methods
address Gaussian models~\cite{Chang2026}.
Single-copy attainability of the HCRB has been established
for pure-state models~\cite{Matsumoto}, and explicit
collective measurement schemes are known for qubit
models~\cite{GutaJanssensKahn}.
Further advances include tight Fisher-information
trade-offs and attaining measurements~\cite{WangPRL,WangPRA},
experimental demonstrations and analyses of collective
measurement advantages~\cite{ConlonCollective,DasCollective},
randomized single-copy measurement schemes
~\cite{ZhouChen2026}, and hierarchies of quantum
Cram\'er--Rao saturation conditions~\cite{ImaiYangPezze2026}.
Despite these advances, a general analytical solution
to the HCRB and a constructive characterization of
its single-copy attainability remain elusive.

Here we develop a general analytical theory of the HCRB
and its single-copy attainability. 
We derive explicit spectral expressions for both the
HCRB and the complete family of minimizing Hermitian
observables in terms of the $\beta$-logarithmic derivatives
($\beta$LDs) and their associated QFIMs~\cite{Yamagata}, and establish a necessary and sufficient
condition for single-copy attainability.
For pure-state models, we explicitly construct an optimal
measurement and estimator from weakly commuting optimal
observables.
Our analysis further reveals that the entire family
of weighted Holevo bounds is equivalent to a continuous
family of $\beta$-QCRBs, providing an intrinsic,
weight-independent generalization of the conventional
SLD QCRB that incorporates measurement incompatibility. Finally,
we illustrate our theory through joint phase--loss
estimation in a conventional optical interferometer
under realistic experimental conditions.

\section{The Multiparameter Estimation Framework}

We consider a quantum estimation model described by a
density operator $\rho_{\bm\theta}$ that depends smoothly
on $n$ unknown parameters
$\bm\theta=(\theta_1,\dots,\theta_n)^\top
\in\Theta\subset\mathbb R^n$, with true values
$\bm\theta_0$.
An estimation strategy $\mathcal S=\{\hat{\bm\theta}|M\}$
consists of a positive operator-valued measure (POVM)
$M=\{M_\omega\ge0,\,\sum_\omega M_\omega=I\}$ and a
classical estimator $\hat{\bm\theta}=\{\hat{\bm\theta}_\omega\}$
that maps each measurement outcome $\omega$ to a vector
of parameter estimates $\hat{\bm\theta}_\omega$.
The corresponding MSE matrix $C_{\mathcal S}$ has entries
\begin{equation}
    [C_{\mathcal S}]_{jk}
    =\sum_\omega
    (\hat\theta_{j|\omega}-\theta_{0,j})
    (\hat\theta_{k|\omega}-\theta_{0,k})p_\omega,
\end{equation}
where $p_\omega=\tr(\rho_{\bm\theta}M_\omega)$.
Throughout, all quantities and derivatives are evaluated
at $\bm\theta_0$, and we write
$\rho=\rho_{\bm\theta_0}$ and
$\partial_j=\partial/\partial\theta_j$.

For locally unbiased estimators satisfying
$\sum_\omega\hat\theta_{j|\omega}p_\omega=\theta_{0,j}$
and
$\sum_\omega\hat\theta_{k|\omega}\partial_jp_\omega
=\delta_{jk}$,
the MSE matrix coincides with the covariance matrix
and satisfies the classical and quantum
Cram\'er--Rao inequalities
$ C_{\mathcal S}\ge F_M^{-1}\ge J^{-1}$, 
where $F_M$ and $J$ are the classical Fisher information
matrix and the SLD QFIM, with entries
$[F_M]_{jk}=\sum_\omega p_\omega
(\partial_j\ln p_\omega)(\partial_k\ln p_\omega)$
and $J_{jk}=\tr(\partial_j\rho L_k)$, respectively, with
the SLDs $L_j$  defined by
$\partial_j\rho=(\rho L_j+L_j\rho)/2$
~\cite{Helstrom1976}.
For a single unknown parameter, a measurement in the
eigenbasis of the SLD extracts the full quantum Fisher
information and attains the SLD QCRB at $\bm\theta_0$
when paired with a suitable locally unbiased estimator
~\cite{BraunsteinCaves}.
In multiparameter estimation, however, the measurements
that attain the precision limits along different
parameter directions need not be compatible. In what follows, we assume that $\boldsymbol\theta_0$ is an interior point,
that $\rho$ has finite rank $r$, and that the SLD QFIM
$J$ is positive definite.

The HCRB accounts for this measurement incompatibility
through an optimization over Hermitian observables
~\cite{Holevo}.
For a real symmetric positive-definite weight matrix $W$
specifying the relative weights of the parameter errors, the optimal single-copy
precision satisfies
\begin{equation}
    C_{\bm\theta}[W]
    :=\inf_{\mathcal S}\tr(WC_{\mathcal S})
    \ge C_H[W],
\end{equation}
where the infimum is taken over all single-copy estimation strategies
locally unbiased at $\bm\theta_0$ and
the HCRB reads
\begin{equation}\label{hcrbo}
    C_H[W]=\min_{\bm X\in\mathcal X}
    \left\{
    \tr(W\Delta_{\bm X}^{\rm Re})
    +\tr\big|\sqrt W\Delta_{\bm X}^{\rm Im}\sqrt W\big|
    \right\},
\end{equation}
where
$\mathcal X=\{\bm X\mid X_j=X_j^\dagger,\,
\tr(\rho X_j)=0,\,
\tr(\partial_j\rho X_k)=\delta_{jk}\}$
is the set of locally unbiased observable tuples
$\bm X=(X_1,\ldots,X_n)$, irrespective of their measurement
compatibility.
The correlation matrix
$[\Delta_{\bm X}]_{jk}=\tr(\rho X_jX_k)$
is decomposed into its real and purely imaginary
components,
$\Delta_{\bm X}^{\rm Re}
=(\Delta_{\bm X}+\Delta_{\bm X}^*)/2$
and
$\Delta_{\bm X}^{\rm Im}
=(\Delta_{\bm X}-\Delta_{\bm X}^*)/2$.
The two terms in Eq.~\eqref{hcrbo} represent the weighted
symmetrized covariance and the contribution arising from
the mean noncommutativity of the observables, respectively.

Under the usual regularity conditions, the HCRB is
asymptotically attainable,
$\lim\limits_{N\to\infty}N\inf_{\mathcal S_N}
\operatorname{Tr}(WC_{\mathcal S_N})=C_H[W]$,
where the infimum is over all locally unbiased strategies
on $N$ copies, including collective measurements.
The bound is additive, $C_H[W]=N C_H[W|\rho^{\otimes N}]$. 
Although the bound is determined by the single-copy
model, its attainment may require collective measurements
acting jointly on multiple copies
$\rho_{\bm\theta}^{\otimes N}$ with $N$ tending to infinity.
If the HCRB is attainable on a single copy, independent
repetition achieves the corresponding $N$-copy precision
limit without collective measurements.

To develop an analytical treatment of Eq.~\eqref{hcrbo},
we introduce the $\beta$-logarithmic derivatives
($\beta$LDs) $\bm L^\beta=\{L_j^{(\beta)}\}$
~\cite{Yamagata}, defined by
\begin{equation}\label{def}
    \partial_j\rho
    =\frac{1+\beta}{2}\rho L_j^{(\beta)}
    +\frac{1-\beta}{2}L_j^{(\beta)}\rho,
\end{equation}
where $\beta\in[-1,1]$.
The $\beta$LDs recover the SLDs at $\beta=0$ and,
for full-rank models, the right and left logarithmic
derivatives at $\beta=1$ and $-1$, respectively
~\cite{YuenLax,Belavkin}.
They can be chosen to satisfy
$L_j^{(\beta)\dagger}=L_j^{(-\beta)}$,
with associated QFIMs
$[J_\beta]_{jk}=\tr(\partial_j\rho L_k^{(-\beta)})$
and $J_0=J$.
Unlike the real symmetric SLD QFIM, the generalized
QFIMs for $\beta\ne0$ can acquire imaginary antisymmetric
components that encode information about measurement
incompatibility.
For rank-deficient models, Eq.~\eqref{def} may have
no solution at $\beta=\pm1$.
We show, however, that the inverse QFIMs possess finite
one-sided limits
$S_\pm:=\lim_{\beta\to\pm1}J_\beta^{-1}$,
for which explicit expressions are derived in the
Supplemental Material.
Defining $J_{\pm1}^{-1}:=S_\pm$ extends
$J_\beta^{-1}$ continuously to the entire interval
$[-1,1]$, over which it is matrix concave and satisfies
the generalized quantum Cram\'er--Rao inequalities
$
    C_{\mathcal S}\ge F_M^{-1}\ge J_\beta^{-1}
$ with $|\beta|\le1$.

Although the $\beta$LDs provide a continuous family
of quantum precision bounds, they are generally
non-Hermitian for $\beta\ne0$ and thus lack a direct
interpretation as measurement observables.
The HCRB, on the other hand, is formulated in terms
of Hermitian observables.
In what follows, we establish an analytical connection
between the generalized QFIMs and the Holevo optimization
and show how the minimizing Hermitian observables can
be recovered from the $\beta$LDs.
%%%%%%%%%%%%%%%%%%%%%%%%%%%%%%

%%%%%%%%%%%%%%%%%%%%%%%%%%%

\section{Results}

\textbf{Theorem 1.} (Explicit HCRB) \textit{For the simultaneous estimation of multiple parameters of a general quantum state, the HCRB for a given weight matrix $W$ reads}
\begin{equation}\label{hcrb}
    C_H[W]    =\max_{Y\in\mathcal Y} \sum_{\beta\in\sigma(iY)} \Tr\left(\sqrt W P_\beta\sqrt W J_\beta^{-1}\right),
\end{equation}
\textit{where $\mathcal Y=\{Y\in\mathbb R^{n\times n}\mid Y^{\mathsf T}=-Y,\,-I\le iY\le I\}$, $\sigma(iY)$ denotes the spectrum of $iY$, and $P_\beta$
is the spectral projector associated with its eigenvalue $\beta$.}

The key observation underlying Theorem~1 is that the
original definition of the HCRB in Eq.~\eqref{hcrbo}
can be recast as a min--max problem whose order of
optimization can be interchanged,
\begin{equation}\label{minmax}
    C_H[W]
    =\min_{\bm X\in\mathcal X}\max_{Y\in\mathcal Y}
    f(\bm X,Y)
    =\max_{Y\in\mathcal Y}\min_{\bm X\in\mathcal X}
    f(\bm X,Y),
\end{equation}
where
$f(\bm X,Y)=
\Tr[\sqrt W(I+iY)\sqrt W\Delta_{\bm X}]$.
The first equality in Eq.~\eqref{minmax} follows from
the dual representation of the trace norm,
$\Tr|A_X|=\max_{Y\in\mathcal Y}\Tr(iYA_X)$,
where $A_X=\sqrt W\Delta_{\bm X}^{\rm Im}\sqrt W$.
The second follows from Sion's minimax
theorem~\cite{Sion,Kjeldsen,Watrous}:
$f(\bm X,Y)$ is continuous, convex in $\bm X$ and
affine in $Y$, with both $\mathcal X$ and $\mathcal Y$
being convex and the latter compact.
Finally, for a fixed $Y\in\mathcal Y$, the constrained
quadratic minimization over $\bm X\in\mathcal X$
can be solved explicitly using Lagrange multipliers
to enforce the local-unbiasedness conditions.

Some remarks are in order.
First, the objective function
$C_Y[W]:=\sum_\beta
\Tr(\sqrt W P_\beta\sqrt WJ_\beta^{-1})$
is continuous on $\mathcal Y$, including its boundary
where $\beta=\pm1$ may occur in the spectrum of $iY$
(Supplemental Material).
Since $\mathcal Y$ is compact, the existence of a
maximizer $Y_\star\in\mathcal Y$ satisfying
$C_H[W]=C_{Y_\star}[W]$ is guaranteed.
Second, interchanging the two optimizations allows
the minimization over observables to be evaluated
explicitly, leaving only an optimization over the
parameter-space matrix $Y$.
This involves $n(n-1)/2$ real variables, independent
of the dimension of the probe Hilbert space.
Moreover, whereas any admissible choice of observables
in Eq.~\eqref{hcrbo} provides an upper bound on
$C_H[W]$, every feasible $Y$ in Eq.~\eqref{hcrb}
provides a lower bound on the weighted estimation
error,
$C_{\bm\theta}[W]\ge C_H[W]\ge C_Y[W]$.
The new representation therefore provides meaningful
precision bounds even before the maximization over
$Y$ is completed.
Third, $J_\beta^{(N)}=NJ_\beta$ for $|\beta|<1$,
and continuity gives $S_\pm^{(N)}=S_\pm/N$.
Substituting these relations into Eq.~\eqref{hcrb} establishes
$C_H^{(N)}[W]=C_H[W]/N$.

Equation~\eqref{hcrb} also shows how the
continuous family of $\beta$-dependent QFIMs determines
the HCRB. The spectral projectors $P_\beta$ resolve parameter
space into sectors associated with different $\beta$
values. Thus, rather than being governed by a single QFIM,
the HCRB generally involves an optimized combination
of different $\beta$-dependent information geometries.
The optimization determines both the values of $\beta$ and the
parameter subspaces on which the corresponding inverse QFIMs
contribute.

In addition to determining the HCRB, the minimization
in Eq.~\eqref{minmax} provides access to the observables
underlying the precision bound.
For each $Y\in\mathcal Y$, the constrained minimization
yields a family of locally unbiased Hermitian observables (see SM), referred to as canonical,
\begin{equation}
\bm X_Y^0=\sum_{\beta\in\sigma(iY)}
\frac{1}{\sqrt{W}}\,P_\beta\sqrt WJ_\beta^{-1}\cdot\bm L^\beta
\label{eq:observable-recovery}
\end{equation}
achieving $C_Y[W]$. At $\beta=\pm1$, the product
$J_\beta^{-1}\cdot\bm L^\beta$ is understood as its
one-sided limit from $|\beta|<1$.
Although these observables need not commute, their
nonuniqueness, inherited from that of $\beta$-LD related to the kernel of the states, provides additional freedom that can be
exploited to establish measurement compatibility. 
To accommodate this freedom, we allow a
parameter-independent isometric embedding of the
quantum statistical model into a higher-dimensional
Hilbert space, enlarging the kernel of $\rho$ while
preserving the information encoded in the state
and its derivatives, and hence the QFIMs.
Moreover, since any POVM can be realized as a
projective measurement through Naimark
dilation~\cite{Watrous,GeneralNaimark},
we may work directly with projective measurements
in the enlarged Hilbert space without restricting
the class of measurements.

\textbf{Theorem 2.} (Single-copy attainability) \textit{
The HCRB can be attained by a single-copy measurement if and only if the following family of observables  
\begin{equation}
\bm X_Y=\bm X_Y^0+\bm Z_0+\sum_{\pm}
\frac{1}{\sqrt{W}}\,P_\pm\sqrt W\cdot\bm Z_\pm
\label{eq:observable-recovery2}
\end{equation}
admits a commuting set, embedded in some enlarged Hilbert space if needed. Here $Y\in\mathcal Y$, $\bm Z_0$ is an arbitrary tuple of Hermitian operators supported on the kernel of \(\rho\), and \(\bm Z_+\) consists of \(n\) support-to-kernel operators satisfying \(\operatorname{Tr}(\partial_j\rho \bm Z_{+})=0\) for all \(j\), with \(\mathbf Z_-=\mathbf Z_+^\dagger\). 
}

Since $\mathbf X_Y^0$ minimizes the quadratic form $f_Y(\bm X)=f(\bm X,Y)$
on $\mathcal X$ and $f_Y(\mathbf X_Y-\mathbf X_Y^0)=0$,
we have $f_Y(\mathbf X_Y)=f_Y(\mathbf X_Y^0)=C_Y[W]$.
If $\mathbf X_Y$ is commuting, its joint spectral
measurement has weighted MSE $C_Y[W]$. Hence
$C_Y[W]\ge C_{\bm\theta}[W]\ge C_H[W]\ge C_Y[W]$,
which proves sufficiency.
Conversely, consider any single-copy strategy $\bm X_\Pi$ attaining the HCRB constructed from a PVM $\Pi$ on an enlarged Hilbert space if needed and we have $\Delta_{\bm X_\Pi}=C_{\mS}$. For every maximizing $Y_\star$, the quadratic identity gives
$
    f_{Y_\star}(\bm X_\Pi-\bm X_{Y_\star}^0)
    =\Tr(WC_{\mS})-C_{Y_\star}[W]=0
$. 
The null condition gives the block structure in Eq.~\eqref{eq:observable-recovery2}.
Local unbiasedness requires the first derivatives of the expectation
values of the two off-diagonal terms to sum to zero. After
multiplication by $\sqrt W$ they lie in the orthogonal
ranges of $P_+$ and $P_-$, so each vanishes separately.
This proves necessity. 

Let $Y_*$ maximize $C_Y[W]$ and denote the corresponding
canonical observables by $\bm X_*^0$. As shown in the
Supplemental Material, the complete family of observables
minimizing the Holevo functional is given by Eq.~\eqref{eq:observable-recovery2}
with $Y=Y_*$ subject to the additional constraint
$A_-\ge\sqrt W\Delta_{\bm X-\bm X_*^0}\sqrt W$,
where $A_\pm=|A_{\bm X_*^0}|\pm A_{\bm X_*^0}$,
with equality if and only if the observables are weakly
commuting. In particular, the canonical observables
themselves are optimal.
A weakly commuting completion always exists
and is given explicitly by
\begin{equation}\label{eq:explicit-completion}
\bm X_*=\bm X_*^0+
\left(\sqrt{W^{-1/2}A_+W^{-1/2}}\cdot\bm V
+\mathrm{h.c.}\right),
\end{equation}
where $\bm V=(V_1,\ldots,V_n)$ consists of isometries
from the support of $\rho$ to mutually orthogonal
subspaces of the additional kernel. All weakly commuting
optimal observables have the same real Gram matrix
$\Delta_{\bm X_*}=\Delta_{\bm X_*^0}^{\rm Re}
+W^{-1/2}|A_{\bm X_*^0}|W^{-1/2}$.
Thus, whenever the HCRB is attainable on a single copy,
the optimal covariance matrix is unique for a given $W>0$.
For pure states, the action of $\bm X_*$ on the single
occupied state vector suffices to construct a strongly
commuting representative, leading to the following
corollary.

{\bf Corollary} {\it 
For every pure-state model satisfying the stated assumptions and every $W>0$, the HCRB is attainable by a single-copy measurement. An optimal strategy can be constructed explicitly from the canonical observables Eq.~\eqref{eq:observable-recovery} and their weakly
commuting completion in Eq.~\eqref{eq:explicit-completion}.
}

Matsumoto gave a single-copy measurement construction for pure-state models~\cite{Matsumoto}, with applications to multiphase estimation~\cite{Pezze}. Our construction follows directly from the weakly commuting optimal observables recovered above. For $\rho=\ketbra\psi\psi$, let $\bm X$ denote
a weakly commuting optimal tuple. It suffices to find commuting estimator observables with
$
    X_{\Pi,j}\ket\psi=X_j\ket\psi$ with $j=1,\ldots,n.
$
Indeed, this equality preserves local unbiasedness and every entry of the Gram matrix. Since $\Delta_{\bm X}$ is real and positive definite, $\ket{e_0}=\ket\psi$ and $\ket{e_j}=\sum_k(\Delta_{\bm X}^{-1/2})_{jk}X_k\ket\psi$ form an orthonormal set. Choose the real orthonormal basis of their span given by
$
    \ket{h_0}\propto\sum_{\ell=0}^n\ket{e_\ell}$ and
  $  \ket{h_r}\propto\sum_{\ell=0}^{r-1}\ket{e_\ell}-r\ket{e_r}$ for 
$ r=1,\ldots,n .$
Every $\braket{h_r}{\psi}$ is nonzero, and the coordinates of each $X_j\ket\psi$ in this basis are real. The estimation strategy includes measurement $\{\Pi_r=\ketbra{h_r}{h_r}\}_{r=0}^n$ with estimator 
    $\hat{\bm\theta}(r)=\bm\theta_0+
    \bra{h_r}\bm X\ket\psi/\braket{h_r}{\psi}$.
Assign $\bm\theta_0$ to the complementary projector $\Pi_\perp=I-\sum_r\Pi_r$ when it is nonzero. The estimator observables $X_{\Pi,j}=\sum_r[\hat\theta_j(r)-\theta_{0,j}]\Pi_r$ strongly commute, and the assigned estimates give $X_{\Pi,j}\ket\psi=\sum_r\Pi_r X_j\ket\psi=X_j\ket\psi$. Their differences from $X_j$ are supported entirely on the kernel of $\rho$, so the measurement preserves the optimal Gram matrix and attains the HCRB.

More generally, any locally unbiased strategy attaining
the HCRB also attains the classical Cram\'er--Rao bound
associated with its measurement $M$, under the usual
regularity conditions.
Indeed, $C_{\mathcal S}\ge F_M^{-1}$ and
$\Tr(WF_M^{-1})\ge C_H[W]$.
Since $W>0$, equality
$\Tr(WC_{\mathcal S})=C_H[W]$ forces
$C_{\mathcal S}=F_M^{-1}$.
In particular, the pure-state strategy constructed
above gives
$C_{\mathcal S}=\Delta_{\bm X}=F_M^{-1}$.

The preceding results determine the ultimate precision
limit and its single-copy attainability for a given
weight matrix $W$.
However, as discussed in the Introduction, estimation
performance is characterized by the MSE matrix itself,
whereas different weight matrices assign different importance to
the parameter errors. We therefore ask what constraints the entire
family of weighted Holevo bounds imposes on the MSE matrix.
The spectral representation in Eq.~\eqref{hcrb} allows these
constraints to be identified explicitly.

\textbf{Theorem 3.} (Intrinsic HCRB)
\textit{A real symmetric MSE matrix $C$ satisfies
the Holevo Cram\'er--Rao inequalities
$\Tr(WC)\ge C_H[W]$ for all positive-definite
weight matrices $W$ if and only if}
\begin{equation}
\label{eq:covariance-region}
    C\ge J_\beta^{-1},
    \qquad -1\le\beta\le1.
\end{equation}

Theorem~3 identifies the intrinsic covariance region
underlying the entire family of weighted Holevo bounds
as the intersection of the matrix constraints
$C\ge J_\beta^{-1}$ for all $\beta\in[-1,1]$,
independent of the choice of weight.
This extends the conventional quantum Cram\'er--Rao formulation
from the SLD QFIM ($\beta=0$) to a continuous family of QFIMs.
Together, they describe the precision constraints imposed by
measurement incompatibility in multiparameter estimation.

\section{Examples}
%\paragraph{Examples.---}
For a pure-state model $\rho=\ketbra\psi\psi$, the quantum
geometric tensor~\cite{ProvostVallee} is
$[J_\circ]_{jk} =\bra{\partial_j\psi}(I-\ketbra\psi\psi) \ket{\partial_k\psi}$.
Its real part $J_{\rm Re}=(J_\circ+J_\circ^*)/2=J/4$
determines the SLD QFIM, while
$J_{\rm Im}=(J_\circ-J_\circ^*)/2$ is purely imaginary
and Hermitian. The SLD QCRB is attainable if and only if
$J_{\rm Im}=0$.
We define the normalized imaginary part and weight matrix by
$\widetilde J_{\rm Im} =J_{\rm Re}^{-1/2}J_{\rm Im}J_{\rm Re}^{-1/2}$ and
$W_J=J^{-1/2}WJ^{-1/2}$.

\begin{figure}[t]
\centering
\includegraphics[width=0.92\columnwidth]{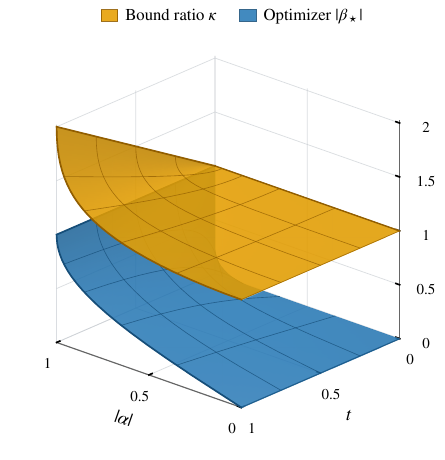}
\caption{Optimal $Y$ and HCRB for two-parameter pure-state models.
The optimal $|\beta_\star|$ (blue) and the ratio
$\kappa(\alpha,t)=C_H[W]/C_S[W]=\max_{|\beta|\le1}f_t(\beta)$
(orange) are plotted as functions of
$|\alpha|$ and $t=2\sqrt{\det W_J}/\Tr W_J$.
For $t=1$, corresponding to $W\propto J$,
$\kappa(\alpha,1)=2/(1+\sqrt{1-\alpha^2})$ and
$|\beta_\star|=|\alpha|/(1+\sqrt{1-\alpha^2})$.
At $|\alpha|=1$, $\kappa=1+t$ and $|\beta_\star|=1$.}
\label{fig:two-parameter}
\end{figure}

For two parameters, every purely imaginary Hermitian $2\times2$ matrix
is proportional to the second Pauli matrix $\sigma_2$.
We can therefore write $\widetilde J_{\rm Im}=\alpha\sigma_2$
and $iY=\beta\sigma_2$, with $|\alpha|\le1$ and $|\beta|\le1$.
Let $t=2\sqrt{\det W_J}/\Tr W_J\in(0,1]$, where $t=1$
corresponds to $W\propto J$.
The $Y$-bound in Eq.~\eqref{hcrb} gives
$\frac{C_Y[W]}{C_S[W]} =\frac{(1-\beta^2)(1+\alpha t\beta)} {1-\alpha^2\beta^2} =:f_t(\beta)$,
where $C_S[W]=\Tr W_J$.
For $|\alpha|<1$, $f_t$ is strictly concave and its unique
maximizer $\beta_\star(\alpha,t)\in(-1,1)$ satisfies
$f_t'(\beta_\star)=0$. Thus
$C_H[W]=f_t(\beta_\star)\Tr W_J$.
For $|\alpha|=1$, the fraction extends continuously to
$f_t(\beta)=1+\alpha t\beta$, giving
$\beta_\star=\alpha$ and $C_H[W]=(1+t)\Tr W_J$.
In Fig.~\ref{fig:two-parameter}, the blue surface gives the
magnitude of the optimal $\beta_\star$, while the orange surface
gives the resulting ratio $\kappa=f_t(\beta_\star)=C_H[W]/C_S[W]$.
This ratio equals $1$ at $\alpha=0$ and increases with $t$
for fixed $|\alpha|>0$.
The largest increase occurs at $t=1$, when $W\propto J$ and
both normalized parameter directions receive equal weight.

For pure-state models with any number of parameters, $W=J$ gives
$W_J=I$, so all normalized parameter directions have equal weight.
The maximization in Eq.~\eqref{hcrb} then separates into scalar
problems associated with the eigenvalues $\alpha$ of
$\widetilde J_{\rm Im}$.
Each $(1-\beta^2)/(1-\alpha\beta)$ is maximized at
$\beta=\alpha/(1+\sqrt{1-\alpha^2})$.
These maxima are attained simultaneously by choosing $iY_\star$
with the same eigenvectors and the corresponding optimal $\beta$ values.
Hence $C_H[J]=\sum_\alpha 2/(1+\sqrt{1-\alpha^2})$,
with eigenvalues counted with multiplicity and $\alpha=\pm1$
included by continuity.

We next consider the simultaneous estimation of phase and photon loss
in a two-mode Mach--Zehnder interferometer~\cite{Crowley,SDP}.
A sample in one arm acts on the input state
$\ket{\psi_{\mathrm{in}}}=\sum_{k=0}^Nc_k\ket{k,N-k}$,
with fixed total photon number $N$, by inducing a phase shift
$e^{ik\phi}$ and photon loss with transmissivity $0<\eta<1$.
In the component $\ket{k,N-k}$, $k$ photons traverse the sample arm
and $N-k$ photons travel through the other arm.
Tracing over the lost photons gives the mixed state
$\rho=\sum_{l:p_l>0}p_l\ketbra{\psi_l}{\psi_l}$, where
$\ket{\psi_l}=p_l^{-1/2}\sum_{k=l}^N c_ke^{ik\phi}\sqrt{B_l^k(\eta)}\ket{k-l,N-k}$,
$B_l^k(\eta)=\binom{k}{l}\eta^{k-l}(1-\eta)^l$, and
$p_l=\sum_{k=l}^N|c_k|^2B_l^k(\eta)$ is the probability of losing
$l$ photons. Each loss sector has total photon number $N-l$, so
the conditional states $\ket{\psi_l}$ occupy mutually orthogonal
subspaces. The SLD QFIM is
$J=\operatorname{diag}(J_\phi,J_\eta)$, with
$J_\eta=\sum_k k|c_k|^2/[\eta(1-\eta)]$ and
$J_\phi=4\eta^2(J_\eta-F_\eta)$, where
$F_\eta=\sum_{l:p_l>0}(\partial_\eta p_l)^2/p_l$ is the classical
Fisher information from the number of lost photons. The loss
probabilities are independent of $\phi$, so measuring $l$ supplies
information about $\eta$ alone. We assume
$J_\phi>0$ so that both parameters are locally identifiable.
Using the homogeneity in $W$, we take $\det W=1$ without loss of
generality. Maximizing $C_Y[W]$ gives $\beta_*=\min\{\beta_W,1\}$,
with $\beta_W=J_\phi/(2\eta F_\eta W_{\phi\phi})$, and the HCRB is
$C_H[W]=C_S[W]+[F_\eta W_{\phi\phi}/(J_\eta J_\phi)]\beta_*(2\beta_W-\beta_*)$,
where $C_S[W]=\Tr(WJ^{-1})$. The corresponding measurement chooses
between the eigenprojectors of
$L_\phi+[qJ_\phi W_{\phi\eta}/(J_\eta W_{\phi\phi})]L_\eta$
and those of $L_\eta$ with probabilities $q$ and $1-q$, respectively,
where $q=[1+(F_\eta/J_\eta)(\beta_W-\beta_*)]^{-1}$.
In particular, $q=1$ for $\beta_W\le1$, whereas $0<q<1$ for
$\beta_W>1$.
Both measurements distinguish the loss sector $l$, and the
measurement choice and outcome are recorded. For $W=I$, the two
settings reduce to the eigenprojectors of $L_\phi$ and $L_\eta$, with
$q=\min\{1,4\eta^2J_\eta/[(1+2\eta)J_\phi]\}$.
For Holland--Burnett input states~\cite{HollandBurnett}, the
Supplemental Material compares $C_H[I]$ with the numerical results
of Ref.~\cite{SDP}.

\section{Discussion and Outlook}

We have expressed the HCRB in terms of the $\beta$-dependent QFIMs
and characterized the observables that minimize it. The remaining
maximization involves $n(n-1)/2$ real variables in parameter space,
independently of the Hilbert-space dimension. The same information
matrices also determine the weight-independent constraints
$C\ge J_\beta^{-1}$ for every $\beta\in[-1,1]$. These constraints
are equivalent to all weighted Holevo inequalities and extend the
SLD QCRB to include measurement incompatibility.
The pure-state example with $W=J$ shows how the
spectral contributions can be optimized separately, while the
phase--loss model admits an explicit solution for arbitrary weights.
For a general model, the maximization over $Y$ may still require
numerical methods.

The complete family of optimal observables also determines what is
required of a measurement attaining the HCRB. A weakly commuting
completion always exists, allowing an enlarged Hilbert space.
For a fixed $W>0$, all weakly commuting optimal observables have
the same real Gram matrix. Thus,
whenever the HCRB is attainable on a single copy, the optimal
covariance matrix is unique for each $W>0$, although the measurement
and estimator need not be unique. For pure states, the weakly
commuting observables lead directly to an explicit optimal
measurement. In the phase--loss mixed-state model, the freedom in
Theorem~2 gives strongly commuting observables whose joint
measurement is equivalent to a probabilistic choice of two
projective measurements on the original system. This construction
attains the HCRB for every positive-definite weight matrix. For
general mixed-state models, the commutation conditions must still
be solved within the optimal family.
Comparisons with the Nagaoka--Hayashi bound and conic formulations
for single-copy measurements may help resolve this question
\cite{ConlonNH,HayashiOuyang}, while collective measurement schemes
provide another way to approach the Holevo limit~\cite{Tsang2026}.

The measurement constructions apply to a fixed statistical model
at a specified estimation point. When the parameters are initially unknown,
their implementation requires a preliminary estimate or an
adaptive procedure. Optimizing state preparation and controls,
and restricting the measurements to those available experimentally,
introduce additional questions. These are also relevant to phase
estimation with auxiliary systems and phase-sensitive measurements
\cite{SongAgnostic,YangPhaseSensitive}. The same local results apply
to infinite-dimensional systems when the state and its first
derivatives are supported on a finite-dimensional subspace
(Supplemental Material). Model symmetries may
simplify the spectral maximization and the construction of
measurements for experimentally accessible models.

\textit{Note on independent development.---}\quad
We note a related characterization of the Holevo bound by a family of quantum Fisher information matrices in the September 2026 preprint of Yamaguchi and Tajima~\cite{YamaguchiTajima2026}. We obtained the C-region characterization independently of that preprint; an earlier derivation is documented in Sec.~6.2.4 and Theorem~6.6 of C.~Niu's doctoral thesis~\cite{NiuThesis}, completed in 2022 and published through CNKI in 2025. We deferred a separate preprint of this earlier part of our research so that it could be presented together with the subsequent developments as a unified work.

\end{document}